\documentclass[review,12pt,nonatbib]{elsarticle}

\usepackage[T1]{fontenc}
\usepackage{graphicx}
\usepackage{booktabs}
\usepackage{enumitem}
\usepackage[style=apa,backend=biber,natbib=true]{biblatex}
\usepackage[hidelinks]{hyperref}
\hypersetup{pdftitle={Is AI the new calculator?}}

\makeatletter
\def\ps@pprintTitle{\let\@oddhead\@empty\let\@evenhead\@empty
  \def\@oddfoot{\hfil\thepage\hfil}\let\@evenfoot\@oddfoot}
\makeatother

\graphicspath{{figures/}}

\begin{document}

\begin{frontmatter}
\title{Is AI the new calculator? Gains with the tool and learning without it}
\author[1]{Seyed Mahmoud Sajjadi Mohammadabadi\corref{cor1}}
\ead{mahmoud.sajjadi@gmail.com}
\cortext[cor1]{Corresponding author. ORCID: 0009-0001-9629-9734.}
\affiliation[1]{organization={Independent Researcher},city={Reno},state={NV},postcode={89503},country={USA}}

\begin{abstract}
Generative artificial intelligence (AI) is often called the new calculator: a tool that raises performance in use without weakening what learners can do alone. We tested this claim by separating tests taken with and without the tool. Study~1 synthesized 39 randomized and quasi-experimental studies. AI raised scores on tests that allowed it (Hedges' $g = 0.56$), but its effect on tests without it was small and uncertain ($g = 0.08$, 95\% CI $[-0.11, 0.26]$). In nine studies that tested the same learners both ways, the advantage of AI was 0.75 standard deviations larger on tests with the tool than without it. A post hoc analysis of 130 studies found a small benefit without the tool ($g = 0.20$) that weakened when weaker designs were excluded. On average these estimates resembled calculator benchmarks, though the paired gap was numerically larger than every calculator gap. Study~2 reanalyzed a field experiment with 839 high school mathematics students. Unrestricted AI and a tutor version that withheld answers both raised practice scores, but neither improved scores on the closed-book exam. Students with unrestricted AI asked for answers more often, yet how often they did so was not reliably associated with their exam scores. Given the problem text, the 2023 model answered practice problems incorrectly about half the time, mostly through reasoning errors rather than arithmetic slips. Scores earned with AI do not show what learners can do without it, and evaluations of AI in education should include an assessment completed without the tool.
\end{abstract}

\end{frontmatter}

%======================================================================
\section{Introduction}
\label{sec:intro}

Calculators entered mathematics classrooms after a long debate about whether they would erode basic skills. Evidence from assessments with and without calculator access helped settle the debate. Across many studies, instructional calculator use left unaided operational skills intact or improved them, with a notable exception during initial learning of arithmetic algorithms \parencite{hembree1986,ellington2003}. A popular argument extends this reassurance to generative AI: if calculators left arithmetic competence intact, AI might leave independent reasoning intact. Whether it does depends on how learners use the tool, whether to obtain answers or help, and on how they judge their own competence from its fluent output.

The tools differ in the operations they perform. An arithmetic calculator executes an expression that the learner has already formulated. Generative AI can take the problem text and return a complete solution, including the formulation. The consequences for learning depend on how the tool's operations relate to the skill the learner is acquiring. We call this relation \emph{target-skill overlap}. The idea is close to the continuum proposed by \textcite{nakamura2026}, in which offloading supports learning when it handles operations peripheral to the learning goal and erodes learning when it bypasses the processing that constitutes that goal unless the learner processes the output. It is also consistent with exploratory evidence that learning outcomes depend on whether language models substitute for or complement the learner's own work \parencite{lehmann2024}. Target-skill overlap provides a way to code this continuum across studies and tools. We examine whether the existing literature permits meaningful distinctions among levels of overlap. At low overlap, offloading can free capacity for the target skill. At high overlap, it can replace the practice through which that skill develops. The negative calculator subgroup estimate during initial algorithm learning in Grade~4 is consistent with high overlap.

Overlap is a task property whose consequences depend on learner behavior. The same AI system can be used to obtain finished answers or to obtain explanations that the learner then applies. Research on help-seeking distinguishes these as executive and instrumental help-seeking \parencite{nelsonlegall1981,aleven2003}, and the distinction may reflect high and low overlap in learner behavior. Learners also judge their own progress from cues such as fluency \parencite{koriat1997}, and fluent answers may lead learners to overestimate their competence and practice less \parencite{bjork2013}.

Previous syntheses report positive average effects. A meta-analysis of 35 experimental studies estimated a moderate positive effect of ChatGPT on student learning outcomes, $g = 0.67$ \parencite{wu2026}, and a systematic review of 69 experimental articles concluded that ChatGPT improves academic performance while reducing mental effort \parencite{deng2025}. The latter review cautioned that many assessments after intervention cannot distinguish the quality of the tool's output from what students learned. It recommended proctored assessments that require students to demonstrate the skill \parencite{deng2025}. When the tool is available during assessment, a positive effect may reflect its competence. Published syntheses combine different learning outcome types, including cognitive, affective and metacognitive measures \parencite{doo2026}. Assessment access is a separate distinction. Syntheses that separate the assessment conditions report a similar pattern. In a preprint meta-analysis of school mathematics studies, effects measured while students had access to the tool ($g = 0.62$) were near zero on closed book exams ($g = -0.01$; \cite{kuznetsov2026}), and a preprint umbrella review of 54 meta-analyses concluded that generative AI reliably improves what learners produce with it, whereas its effect on what they can do without it remains uncertain \parencite{cetin2026}. A recent review likewise separates assisted performance from immediate and delayed testing without AI \parencite{wei2026}.

Studies that distinguished assessment access reported smaller effects after tool removal \parencite{bastani2025,liu2026}. A retention study found lower scores after learning supported by ChatGPT, although access at assessment remained unclear \parencite{barcaui2025}. In a randomized study of non-generative feedback for peer review, students tended to rely on the assistance. Self-monitoring checklists only partly compensated for its withdrawal \parencite{darvishi2024}. University students who researched a socio-scientific issue with a large language model reported lower cognitive load than students who used a search engine, but they produced reasoning of lower quality \parencite{stadler2024}, a pattern consistent with the gap between performance and learning described below. Other studies report learning benefits. Learning gains in algebra did not differ reliably between hints generated by a language model and hints written by human tutors \parencite{pardos2024}, and an AI tutor based on research outperformed in-class active learning in a university physics course \parencite{kestin2025}. These findings suggest that the format of AI help matters for learning.

Learner interaction with the tool has received less empirical attention. Observations of novice programmers suggest that generative AI accelerated students who already knew what to do, whereas students who struggled compounded their metacognitive difficulties and finished with an inflated sense of competence \parencite{prather2024}. In a survey of knowledge workers, greater confidence in generative AI was associated with less self-reported critical thinking during tasks with AI \parencite{lee2025}. In a controlled experiment, structured guidance on how to query a language model reduced the frequency with which students pasted assignment questions directly into it \parencite{kumar2024}. Earlier work on intelligent tutoring systems found that feedback that improved students' help-seeking did not by itself improve domain learning \parencite{aleven2016}. Help-seeking is a candidate mechanism whose association with learning requires testing.

Existing syntheses that separate assisted from unaided performance are recent, confined to one domain or to the level of reviews, and do not code target-skill overlap. The closest synthesis, \textcite{kuznetsov2026}, compares assessment conditions between studies in school mathematics; it does not estimate the contrast within learners or across domains. Few studies link learners' observed interactions with the AI to what they can do without it. Voinea and colleagues analyzed the calculator analogy conceptually \parencite{voinea2026}. We extend this discussion with a quantitative benchmark.

\begin{figure}[t]
\centering
\includegraphics[width=\linewidth]{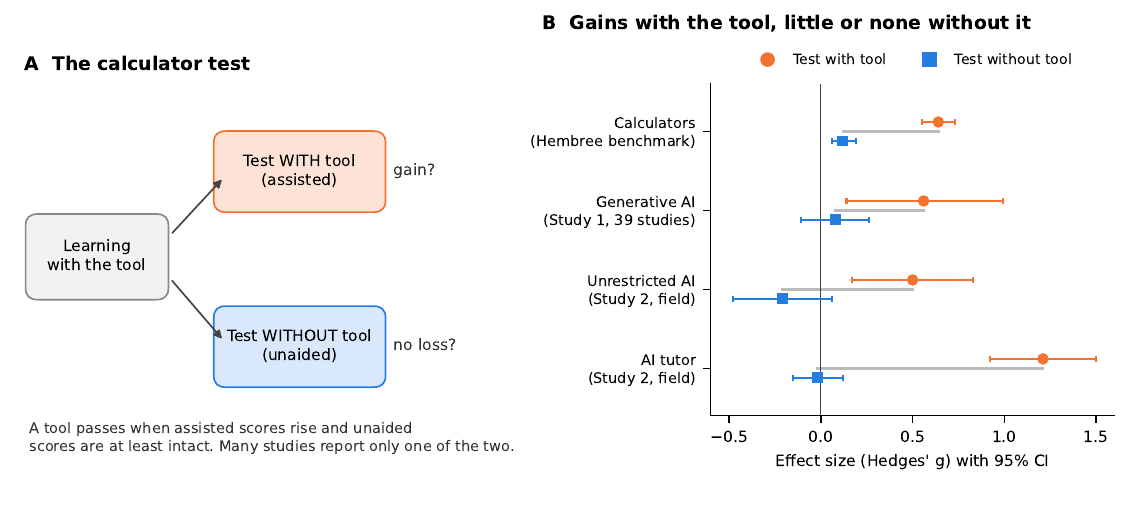}
\caption{Overview. (A) The calculator test requires both an assisted and an unaided assessment. (B) Pooled effects with the tool permitted and removed for the calculator benchmark \parencite{hembree1986}, the primary AI meta-analysis (Study~1) and the two AI conditions of the field experiment (Study~2a). Bars are 95\% confidence intervals.}
\label{fig:overview}
\end{figure}

This article asks whether generative AI passes what we call the calculator test. A tool passes when it raises performance while it is available and leaves performance without it at least intact. The test requires both outcomes, and calculator research supplies reference values for each. The article makes three contributions. First, Study~1 synthesizes studies across domains that measured the same learners with and without the tool, estimates the gap between assisted and unaided performance within those learners, and compares it with published calculator benchmarks. Second, Study~2 reanalyzes a field experiment \parencite{bastani2025} with inference that accounts for its 44 classes, a direct test of the gap and a power analysis. The point estimates are unchanged, but the reanalysis shows that the experiment could not distinguish a moderate unaided harm from no effect. Third, Study~2 links the help-seeking coded in each student's own messages to that student's unaided exam scores and calibration, with a human check of the coding. Target-skill overlap is offered as an interpretive lens. Because nearly all available outcomes involved full overlap, neither study could test it. The contribution is behavioral: whether a tool supports learning depends on what learners delegate to it and on whether assessment observes them without it, not on the tool's average effect. Figure~\ref{fig:overview} summarizes the test and the main estimates.

\section{Proposed framework and hypotheses}
\label{sec:theory}

\subsection{Learning and performance are different targets}

Performance during practice is an imperfect measure of learning. Conditions that raise performance during practice can leave durable, independent competence unchanged or reduced, and conditions that slow practice can improve later retention and transfer \parencite{soderstrom2015}. Evaluating a tool used during learning therefore requires assessment during tool access and after removal. The calculator literature drew the same distinction between tests that permitted and tests that withheld the calculator \parencite{hembree1986}. We use it as the organizing contrast for both studies.

\subsection{Cognitive offloading and target-skill overlap}

Cognitive offloading is the use of physical action or an external aid to reduce internal processing demands \parencite{risko2016}. Offloading can change what learners remember without necessarily impairing learning. People who expect information to remain available recall it less well and remember instead where to find it \parencite{sparrow2011}. Its consequences depend on the relation between offloaded operations and the target skill. We call this relationship \emph{target-skill overlap}: the extent to which the tool can perform the skill that the assessment measures. At low overlap, such as arithmetic execution during a task involving problem solving, offloading can free capacity for the target skill. At high overlap, offloading removes the practice through which the skill is acquired. The clearest harm in the calculator syntheses, at Grade~4 during initial algorithm learning, occurred when the calculator performed the procedure being taught \parencite{hembree1986}; smaller negative estimates appear in some later subgroups, such as studies of graphing calculators of procedural skills \parencite{ellington2006}. Generative AI differs from an arithmetic calculator mainly in its breadth: it can formulate a solution from problem text and so can overlap with the target skill in most academic tasks.

\subsection{Generation, worked examples, and a competing prediction}

Two lines of research make opposite predictions about receiving complete solutions. Information that learners generate is remembered better than information they read \parencite{slamecka1978}, which predicts that obtaining finished answers from a tool reduces learning. Research on cognitive load and worked examples predicts the reverse for novices: studying complete solutions can be more efficient than unguided problem solving \parencite{sweller1998,atkinson2000}. Learner behavior may reconcile these accounts. Learners who performed better generated more self-explanations while studying worked examples \parencite{chi1989}. Copying alone may bypass this processing. The relevant behavior is whether learners use the tool to obtain answers or to understand the steps.

\subsection{Help-seeking as the behavioral form of offloading}

Help-seeking research distinguishes \emph{executive} help-seeking, which obtains the answer needed to complete a task, from \emph{instrumental} help-seeking, which obtains an explanation that helps the learner complete a task \parencite{nelsonlegall1981}. In interactive learning environments, learners often use on-demand help ineffectively \parencite{aleven2003}. Executive help-seeking may reflect high target-skill overlap in learner behavior because the learner delegates the skill instead of practicing it. Instrumental help-seeking keeps the target skill with the learner. Under this account, guardrailed designs that withhold answers intervene on help-seeking behavior.

\subsection{Metacognitive monitoring and verification}

Learners judge their own learning from available cues, including the fluency of the material they process \parencite{koriat1997}. Fluent, complete solutions can lead learners to overestimate competence and stop practicing before they establish independent skill \parencite{bjork2013}. Reduced self-regulation of this kind has been described as metacognitive laziness in generative AI use \parencite{fan2024}. A recent study in this journal reported that AI assistance can improve task performance without a corresponding gain in metacognitive accuracy \parencite{fernandes2026}. Verification raises a related problem. Research on automation describes reduced monitoring under competing attentional demands, including when the aid is imperfect \parencite{parasuraman2010}, and that appropriate reliance requires trust calibrated to the aid's actual reliability \parencite{lee2004}. When a tool performs problem setup, detecting a faulty setup requires the same skill the learner is trying to acquire. For a learner, an error in setup is harder to detect than an error in arithmetic execution, which a calculator user can check by estimation.

\subsection{Hypotheses}

Study~1 synthesizes randomized and quasi-experimental studies of learning with and without a tool. Study~2 reanalyzes a field experiment and the learners' chat interactions.

\begin{description}[leftmargin=1.2em,itemsep=2pt]
  \item[H1.] Tool use during learning improves performance on assessments that permit the tool.
  \item[H2.] Effects on assessments that remove the tool are smaller than effects on assessments that permit it, and the gap increases with target-skill overlap.
  \item[H3.] Guardrailed designs that withhold answers reduce the gap in H2.
  \item[H4.] Learners with unrestricted access engage in more executive help-seeking than learners using a guardrailed tutor.
  \item[H5.] Within tool conditions, a higher share of executive help-seeking is associated with lower immediate unaided performance, after adjustment for prior achievement. The worked-example account predicts no such association when answers are followed by requests for explanation.
  \item[H6.] A higher share of executive help-seeking is associated with overconfidence, defined as perceived performance exceeding observed unaided performance.
\end{description}

Because the calculator estimates come from older literatures and serve as an external benchmark, the comparison is posed as a research question. \textbf{RQ1:} Is the gap between assisted and unaided effects larger for generative AI than for calculators, and does any difference shrink when outcomes of comparable target-skill overlap are compared? If the overlap account is correct, AI and calculators follow the same principle and differ mainly in how often their use overlaps with the target skill. The existing literature may or may not identify outcomes of comparable overlap. Where it cannot, the overlap clauses of H2 and RQ1 remain untested.

\begin{figure}[htbp]
\centering
\includegraphics[width=\linewidth]{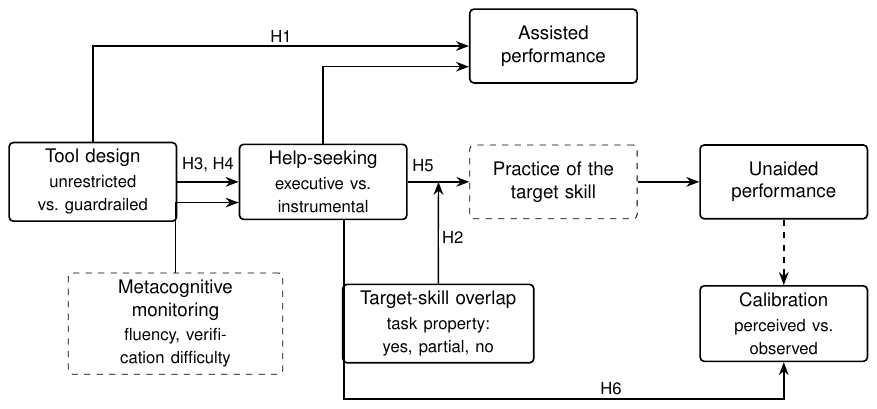}
\caption{Conceptual model of tool design, help-seeking and performance. Solid boxes represent variables observed in at least one study. Dashed boxes represent hypothesized processes that neither study measures directly. Path labels identify the corresponding hypotheses.}
\label{fig:model}
\end{figure}

Figure~\ref{fig:model} summarizes the framework. The model proposes that tool design shapes help-seeking and that executive help-seeking at high target-skill overlap replaces practice of the target skill, lowering unaided performance while leaving assisted performance intact.

%======================================================================
\section{Study 1: Meta-analysis of learning with and without the tool}
\label{sec:study1}

\subsection{Method}

\paragraph{Protocol} The analysis follows an internal, versioned protocol that was not publicly registered. It was written after the original Study~2 results had been published and before any outcome analysis in either study. The protocol records the dates and reasons for amendments. Those made after results were known are labeled post hoc here, and every deviation from the protocol, with its timing and its effect on the results, is listed in the Supplementary Material (Section~S1). The protocol and its dated change log are provided as a supplementary file. Reporting was guided by PRISMA~2020 \parencite{page2021}.

\paragraph{Eligibility} Eligible designs were randomized or quasi-experimental, with a comparison group that did not use the tool. Studies involved learners in formal or informal instruction, provided a generative AI system during learning, and reported a quantitative performance assessment scored independently of the tool. Studies with an active comparator (for example, human tutoring or in-class active learning) were retained with comparator type coded and examined separately. Outcomes based only on perceptions and tasks completed entirely by the tool were excluded.

\paragraph{Search} Generative AI studies were sought in OpenAlex, Crossref, ERIC and preprint servers from November 2022, with backward and forward citation searches from key experiments and recent syntheses. APA PsycINFO (EBSCOhost) and Web of Science Core Collection were searched on December 23, 2026 using title and abstract fields, with dates from November 1, 2022 onward. PsycINFO returned 868 records, all of which were exported. Web of Science yielded 6,093 hits, refined to 5,928 records (articles, proceedings papers and early access), all exported. These later searches entered a post hoc sensitivity analysis. Supplementary Section~S9 reports search strategies, recall checks and screening counts. As external benchmarks, we used published calculator subgroup estimates from \textcite{hembree1986}, \textcite{ellington2003} and \textcite{ellington2006}, by grade and test condition. Meta-analyses were not entered as primary studies.

\paragraph{Screening and coding} Screening, data extraction and coding followed a written codebook (Supplementary Section~S3). Two AI-based coding systems from different developers applied the codebook independently to the full texts, the second without access to the first's codes (complete blinding could not be ensured; Supplementary Section~S3), and their outputs were compared before reconciliation using Cohen's kappa. Disagreements were resolved by applying documented decision rules to quoted source passages, and every decision is listed in the adjudication log. No human rater coded all studies independently, so these agreement values indicate how reproducibly the codebook could be applied. As a human check, the author coded 40 outcomes from 26 primary studies, taken in random order from the full texts and blind to the reconciled codes. Agreement with the reconciled test-condition codes was complete (40 of 40, $\kappa = 1.00$; 16 tool removed, 8 permitted, 16 unclear). Agreement on overlap was 88\%, but chance-corrected agreement was low ($\kappa = 0.23$) because nearly all outcomes were coded as full overlap. Records from the later database searches were sorted by a rule calibrated against reference screening decisions and were then screened and extracted with the same procedure, with a further source check of every tool-removed outcome (Supplementary Section~S9). Each outcome was coded for test condition (tool permitted or tool removed) and for target-skill overlap: \emph{yes} when the tool could perform the assessed skill, \emph{partial} when it performed a component of that skill, and \emph{no} when the offloaded operation lay outside the assessed construct. Guardrail design was coded as unrestricted access, scaffolding, or adaptive tutoring. The protocol designated these three moderators as confirmatory. Delay between learning and assessment, learner level, domain, dose, comparator type, design, model generation and publication status were coded as exploratory moderators. Test condition and overlap were double coded.

\paragraph{Effect sizes} Standardized mean differences were computed as Hedges' $g$ \parencite{hedges1981} from group summaries, test statistics or regression coefficients. For cluster-randomized studies that did not adjust variances, a design effect was applied using the reported intraclass correlation or, if unreported, values of 0.10, 0.20 and 0.30 in sensitivity analyses.

\paragraph{Analysis} The primary estimand was the within-study contrast $g_{\mathrm{removed}} - g_{\mathrm{permitted}}$ for outcomes measured on the same learners. Instruments, constructs and timing could differ. To compute sampling covariance, we varied the assumed correlation between outcomes from 0.2 to 0.8. Secondary models nested effects within studies and samples, included fixed moderators, and used robust variance estimation with the CR2 correction for small samples and Satterthwaite degrees of freedom \parencite{pustejovsky2018}. The primary analysis assumed a correlation of 0.50 and, for cluster designs without adjusted variances, an intraclass correlation of 0.20. Only the sensitivity analysis included outcomes flagged as outside the learning construct, confounded by task order, or compared with a separately run nonrandomized baseline.

The protocol's first option was a joint model of AI and calculator primary studies with tool type as a moderator. Because we did not reextract the calculator primary studies, we used the protocol's fallback. We compared pooled AI estimates with published calculator benchmarks for computational skills using $z$ tests, and documented differences in estimators (Supplementary Section~S1). We report 95\% confidence and prediction intervals, leave-one-study-out influence, and sensitivity to excluding studies at high risk of bias, preprints and quasi-experiments. Small-study effects were examined with one prespecified effect per study using Egger regression, PET-PEESE and a three-parameter selection model where estimable. Certainty was rated using GRADE-style domains. Analyses used Python 3.12 with statsmodels 0.15 and our own implementation of the correlated-effects working model with CR2 corrections, which is available with the code.

\subsection{Results}

\begin{figure}[t]
\centering
\includegraphics[width=\linewidth]{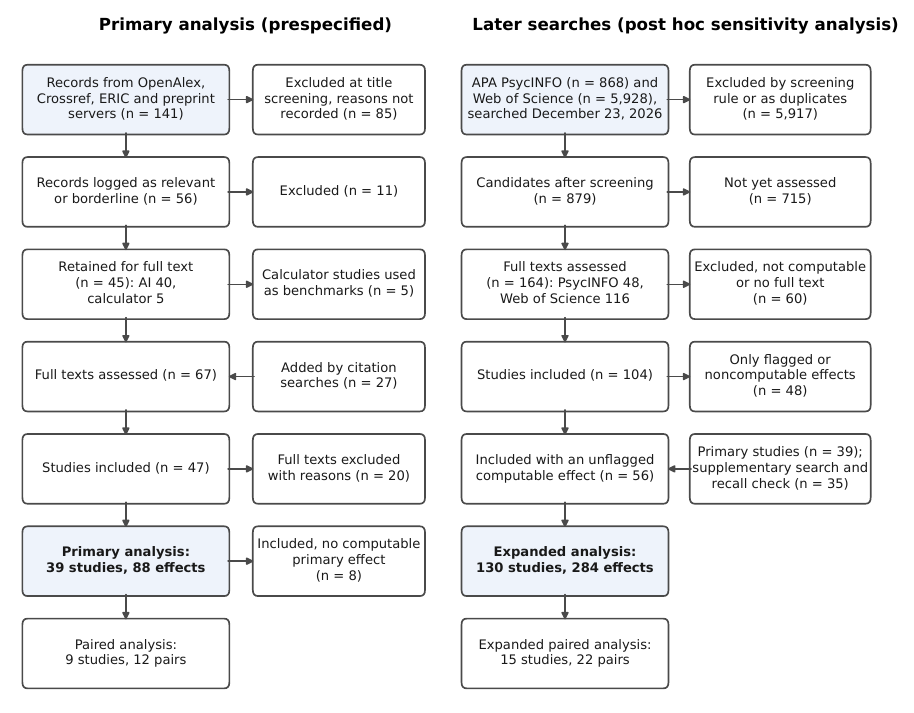}
\caption{Study 1: flow of records and studies (PRISMA 2020) for the primary analysis (left) and for the later searches that entered the post hoc expanded sensitivity analysis (right).}
\label{fig:prisma}
\end{figure}

The initial search identified 141 records, and 56 relevant or borderline records were entered in the screening ledger. Of these, 45 were retained for assessment of full texts (Figure~\ref{fig:prisma}, Supplementary Section~S3), and citation searches raised the number of candidate studies to 67 (five of the 45 records concerned calculators and served only as benchmark sources). Of the 67 assessed in full text, 47 were included and 20 were excluded. Thirty-nine studies contributed 88 computable effects to the primary analysis. Of the eight included studies without effects in the primary analysis, five reported insufficient statistics for randomized or matched contrasts. Three entered only a sensitivity analysis: one because its outcome measured creativity rather than learning, one because its comparison group came from a separately run, nonrandomized baseline, and one because its internally inconsistent statistics implied effects above $g = 6$. The pre-reconciliation comparison of candidate screening decisions yielded 89\% agreement ($\kappa = 0.80$). Agreement on test condition was lower ($\kappa = 0.42$), largely because the same category carried two labels and because one coder inferred tool removal from proctored testing. To resolve disagreements, we coded an outcome as tool-removed only when the report stated that the tool was unavailable at test or learners never controlled it (Supplementary Section~S3).

The most frequent reporting gap concerned the test condition: 16 studies reported an outcome measured without the tool and 14 an outcome measured with it, while 22 did not state whether learners had access to the tool during the assessment. Studies could report outcomes in more than one condition, so these counts sum to more than 39.

\begin{figure}[t]
\centering
\includegraphics[width=\linewidth]{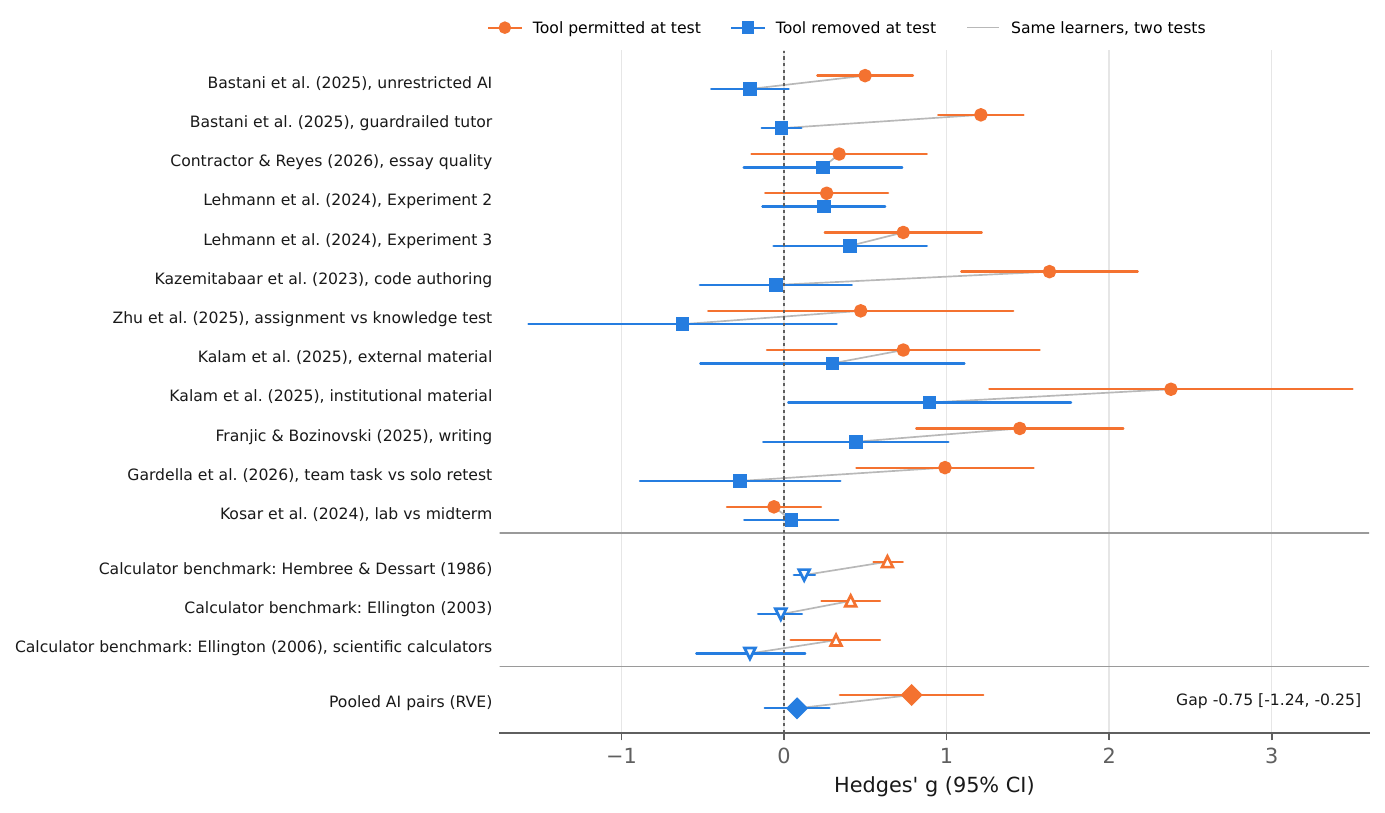}
\caption{Study 1: effects with the tool permitted and removed in the nine studies (12 pairs) that assessed the same learners under both conditions, with external calculator benchmarks and pooled paired AI estimates. Grey lines join the two estimates for the same learners. Open triangles show calculator benchmarks, and diamonds show the pooled estimates from robust variance estimation.}
\label{fig:forest}
\end{figure}

\paragraph{Paired contrasts} Nine studies (12 pairs) measured the same learners with and without the tool (Figure~\ref{fig:forest}). In these pairs, AI raised performance with tool access ($g = 0.78$, 95\% CI $[0.34, 1.23]$), while the estimate after removal was imprecise ($g = 0.08$, $[-0.12, 0.28]$). The within-pair gap was $g = -0.75$, $[-1.24, -0.25]$ (Satterthwaite $\mathit{df} = 7.8$), with a wide prediction interval of $[-2.18, 0.69]$. The gap ranged from $-0.71$ to $-0.75$ across assumed correlations of 0.2 to 0.8 and from $-0.87$ to $-0.62$ when each study was left out in turn. We estimated the gap in a separate model, so it need not equal the difference between component estimates. In 9 of the 12 pairs the tool-permitted outcome was performance on the learning task itself rather than a separate assessment (one more was uncertain), and in most pairs the two outcomes also differed in instrument or timing.

The gap therefore quantifies the difference between assisted and unaided performance. It does not identify a causal loss due to tool removal. Restricting the pairs to separate assessments or to identical instruments left too few studies to estimate (Supplementary Section~S9).

\paragraph{All outcomes} Pooled across studies, the effect was $g = 0.56$, $[0.14, 0.99]$, with the tool permitted (14 studies), $g = 0.08$, $[-0.11, 0.26]$, with the tool removed (16 studies; prediction interval $[-0.56, 0.72]$), and $g = 0.44$, $[0.21, 0.68]$, when the condition was not reported (22 studies). The last estimate lies between the other two and is closer to the tool-permitted estimate. This pattern is consistent with access during some unreported assessments, although it cannot establish such access. In the expanded analysis the unreported estimate exceeded the tool-permitted estimate, so this pattern was not stable. The joint test of test condition was not informative because its denominator degrees of freedom after correction for small samples were about 3 ($F = 2.65$, $p = .21$).

\paragraph{Calculator benchmark} The AI estimates were numerically similar to the calculator benchmark for computational skills, which was fixed before any AI estimate was computed \parencite{hembree1986}: 0.08 against 0.124 with the tool removed (difference $-0.05$, $z = -0.51$, $p = .61$; 90\% CI $[-0.20, 0.11]$) and 0.56 against 0.64 with the tool permitted. A nonsignificant difference does not establish equivalence: a deficit of up to 0.20~SD or an advantage of up to 0.11~SD cannot be excluded. Under the prespecified decision rule, the hypothesis that the tool-removed AI effect is negative and differs from the benchmark was not supported. The paired AI gap ($-0.75$) exceeded the calculator gap ($-0.51$) by 0.23 ($z = -1.05$, $p = .29$). Against the other benchmarks \parencite{ellington2003,ellington2006} the AI gap was larger by 0.02 to 0.35, with no difference reaching significance. Only a variant based on dissertation values, which the protocol named as stand-ins and which were replaced by the journal values after the AI estimates were known, gave a larger difference (0.51, $p = .028$). Supplementary Section~S5 (Table~S11) and Section~S10 report every benchmark, its source and the reasons for each choice.

\paragraph{Moderators} Target-skill overlap could not be tested. Of 34 tool-removed effects, 31 were coded as full overlap, and the other three came from two studies. The two coders agreed on overlap for 81\% of outcomes, but because nearly all outcomes were coded as full overlap, chance-corrected agreement was poor ($\kappa = 0.07$; Supplementary Section~S3). We therefore could not test the overlap clauses of H2 and RQ1. Overlap remains a theoretical proposition. Among tool-removed outcomes, the estimate for unrestricted access was $-0.04$, $[-0.26, 0.18]$, and estimates for scaffolded and tutoring designs were higher by 0.33, $[-0.24, 0.90]$, and 0.18, but too few studies contributed for a reliable test. A nominal difference for partial overlap is likewise uninterpretable because it rested on about one degree of freedom.

\paragraph{Sensitivity and small-study effects} Excluding studies at high risk of bias, preprints, quasi-experiments, studies with active comparators, or the field experiment reanalyzed in Study~2 left the tool-removed estimate between 0.04 and 0.18 (leave-one-out range 0.04 to 0.12) and the paired gap between $-0.94$ and $-0.68$, and every gap interval excluded zero. Tests for small-study effects and a post hoc selection model gave no indication of bias among tool-removed outcomes (selection-adjusted $g = -0.01$, $[-0.23, 0.24]$; Supplementary Section~S10).

\begin{figure}[htbp]
\centering
\includegraphics[width=\linewidth]{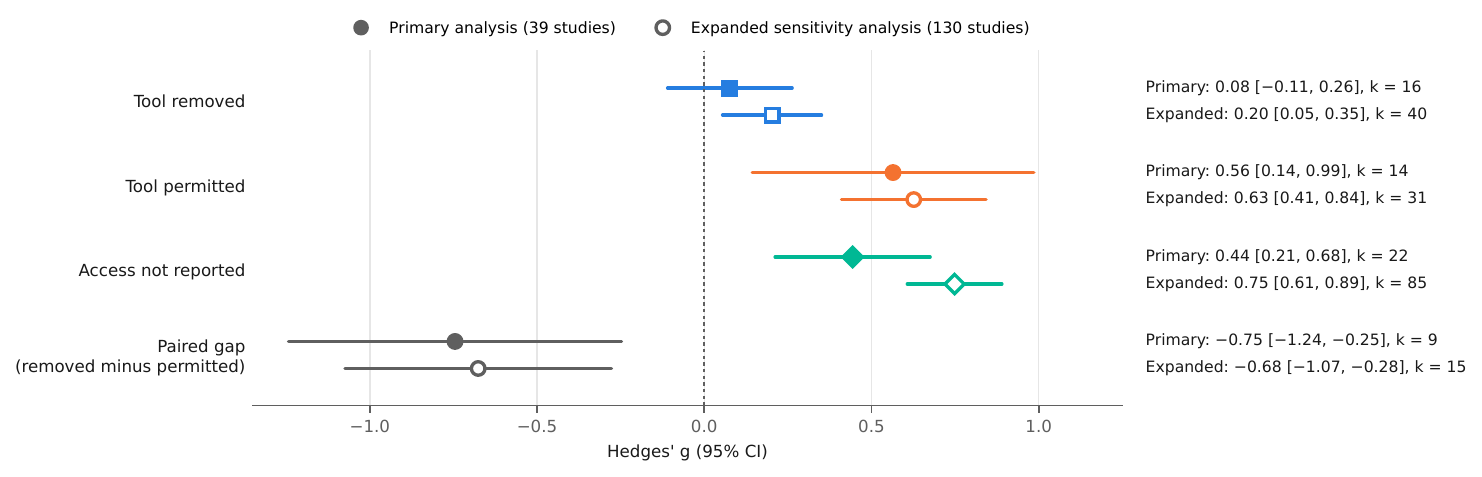}
\caption{Study 1: pooled estimates by assessment access in the primary analysis (filled markers, 39 studies) and in the post hoc expanded sensitivity analysis (open markers, 130 studies). Bars are 95\% confidence intervals from robust variance estimation; $k$ is the number of studies. The paired gap is the within-study difference between tool-removed and tool-permitted outcomes.}
\label{fig:expanded}
\end{figure}

We screened additional studies after the primary results were known. The expanded sensitivity analysis included 130 studies and 284 effects from the supplementary search, the recall check, PsycINFO and Web of Science (Figure~\ref{fig:prisma}, Supplementary Section~S9). It was limited to the full texts the author could obtain, and 715 of 879 candidates from the later searches were not yet assessed. The tool-removed estimate was 0.20, $[0.05, 0.35]$ (40 studies), and the paired gap was $-0.68$, $[-1.07, -0.28]$ (15 studies; Figure~\ref{fig:expanded}). Excluding studies at high risk of bias (0.15) or quasi-experiments (0.14) left intervals whose lower bounds fell just below zero, so a small positive unaided effect is possible but not established. Leave-one-out estimates and a refit without the prioritized batches (0.24) are reported in Supplementary Section~S9. We rate the certainty of the tool-removed estimate as very low, downgraded for risk of bias, inconsistency, indirectness and imprecision.

Disagreements on overlap and guardrail codes were not adjudicated individually, and these codes have no independent human validation, so the moderator results are exploratory.

%======================================================================
\section{Study 2: Help-seeking and unaided performance in a field experiment}
\label{sec:study2}

\subsection{Method}

\paragraph{Data} We reanalyzed the public replication data of \textcite{bastani2025}. In four 90-minute sessions at one high school in Turkey, mathematics classes were assigned to a control condition, unrestricted access to a large language model (unrestricted AI), or a tutor version of the same model that withheld answers and gave hints (guardrailed tutor). Students were randomly assigned to classrooms, and classrooms were assigned to conditions by an integer program that balanced observable characteristics under scheduling constraints. The class was the unit of assignment. Each session had three contiguous parts: a teacher review, an assisted practice period with the assigned tool (Part~2), and a closed-book exam without any tool (Part~3). Excluding honors classes, as in the original main analysis, the sample contains 2{,}848 observations of student sessions from 839 students in 44 classes. The tutor prompt included problem solutions and recommended hints. The tutor condition differs from unrestricted access in guardrails and access to correct answers. This study analyzed only publicly available, de-identified data released by the original investigators, who obtained ethics approval for the original study. No new data were collected and no identifiable information was accessed. Because the analysis used only these public, de-identified data and involved no contact with participants, no additional ethics review was sought.

\paragraph{Study 2a: assisted and unaided performance} We regressed practice and exam scores on condition indicators, prior grade point average, and fixed effects for teacher, session, grader and year. Inference used CR2 standard errors clustered by class with Satterthwaite degrees of freedom \parencite{pustejovsky2018} and restricted wild cluster bootstrap tests. Effects were standardized as Hedges' $g$ using the pooled within-condition SD of single session scores, which matches the scale of studies with a single posttest in Study~1. Standardization by the SD of student means served as a sensitivity analysis (Supplementary Section~S2). We tested equivalence of the tutor and control conditions on the unaided exam using two one-sided tests at $\pm 0.10$~SD. To compare assisted with unaided performance directly, we stacked practice and exam scores in one model with coefficients specific to each outcome, so that the gap $g_{\mathrm{practice}} - g_{\mathrm{exam}}$ and its standard error account for the correlation between each student's two scores. We also report the minimum detectable effect for the exam at 80\% power. These two analyses, a sensitivity analysis of the gap and exploratory analyses by session and by tercile of prior achievement were added to the protocol after the primary estimates were known and are labeled accordingly.

\paragraph{Study 2b: help-seeking} The replication data include the students' messages to the AI: 28{,}666 messages in 7{,}089 conversations from 518 students, forming 1{,}771 student-sessions. Each message was coded as repeating the problem text, asking for the answer, presenting an attempted answer, asking for help (an explanation, a reason, or a hint), or other. We call messages asking for the answer \emph{answer requests}. The first two codes, which correspond to the original authors' superficial categories, constitute executive help-seeking. Submitting the problem text without an attempt delegates its formulation, and asking for the answer delegates its solution. The next two constitute instrumental help-seeking, because the learner retains the attempt and requests information to complete it. Pasting assignment questions directly into a language model has been treated as an unproductive interaction pattern in earlier work \parencite{kumar2024}.

Repetition of the problem text was coded by a fixed rule (first message of a conversation whose character sequence similarity ratio to the problem text, computed with Python's difflib on normalized text, was at least 0.6). The other codes were assigned by two open-weight language models from different developers, using a fixed prompt at temperature zero. Both models ran locally, so the automated coding sent no message off the analysis computer. Agreement between the two models on executive versus other help-seeking was required to reach a Cohen's kappa of 0.70 before outcome linkage. On a stratified random sample of 400 messages, agreement reached 0.60. After the single revision allowed by the protocol, which supplied the preceding AI turn as context, agreement reached 0.696 on a fresh sample of 200. Because this fell short of the threshold, all Study~2b analyses are reported as exploratory. A third model from a third developer resolved disagreements. We applied the same procedure to every message before linking any score to the codes. After outcome linkage, the author coded a stratified random sample of 251 messages with the same codebook, without condition labels or model codes and with the preceding AI turn as context. The preceding turn could reveal the tutor's style of withholding answers, so the coding was not fully blind to condition. In the public data release, Turkish characters often appear as bare Unicode code strings. To read these messages, the coder decoded and translated them with a locally run open-weight language model, so no message text left the analysis computer. The decoding was spot-checked on a few isolated single words, and the coder assigned every code personally. Agreement with the model codes was $\kappa = 0.62$ across the four codes and $\kappa = 0.56$ for answer requests versus other messages (Supplementary Section~S8).

For each student and session, we computed the share of executive messages, the share of instrumental messages, and the share of conversations in which an answer request was followed by a request for explanation.

Perceived performance was measured after each exam (``How well do you think you performed in this quiz?'', five points from very poorly to excellent). We defined overconfidence as standardized perceived performance minus the standardized exam score, with both measures standardized within session. The primary model (H5) regressed the exam score on the session's executive share, with the Study~2a covariates and CR2 inference clustered by class. Secondary models added student fixed effects to use variation across a student's sessions (H5, within-student), tested whether follow-up requests for explanation weakened the association (worked-example account), and regressed overconfidence on executive share (H6). Secondary tests are reported with Holm-adjusted $p$ values. All Study~2b estimates are associations within randomized conditions and are exploratory. We added the coding scheme, models and agreement threshold to the protocol before outcome linkage. The Supplementary Material discloses the message shares by condition viewed during measure development.

\paragraph{Study 2c: reliability of the information environment} The replication data contain ten responses from the original model to each of the 57 practice problems, labeled correct, logical error or arithmetic error. These responses were generated from the problem text, so they describe what the model produced when given the problem rather than the responses students actually received. We summarized error rates with percentile bootstrap intervals over problems.

\subsection{Results}

\begin{figure}[t]
\centering
\includegraphics[width=\linewidth]{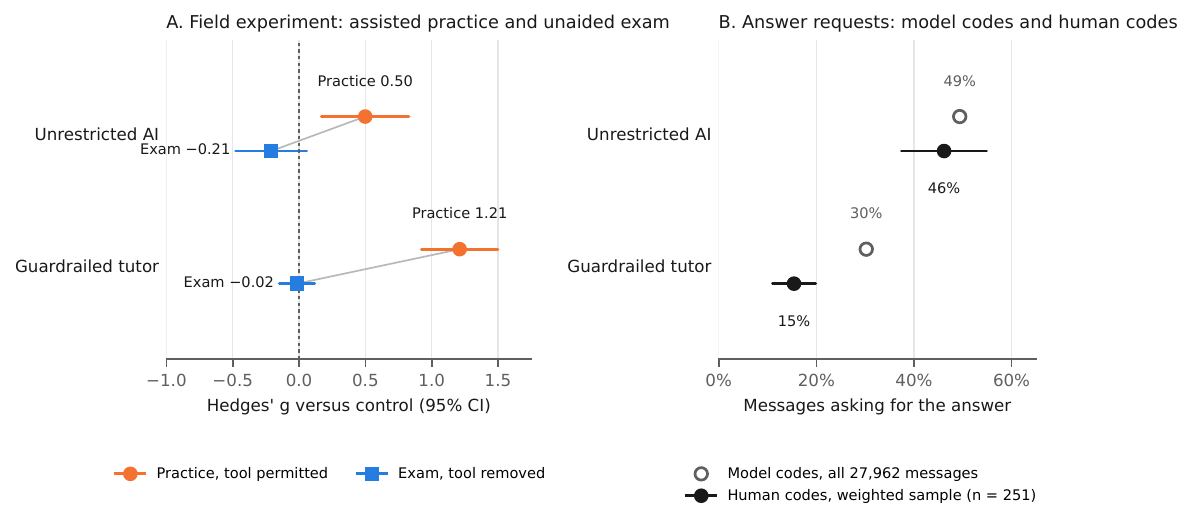}
\caption{Study 2. (A) Effects of unrestricted AI and the guardrailed tutor on assisted practice (tool permitted) and the immediate unaided exam (tool removed), relative to the control condition, with CR2 confidence intervals from 44 classes. (B) Share of messages asking for the answer by condition. Open circles show the model codes for all messages outside the paste rule. Filled circles show the author's codes for a stratified sample of 251 messages, weighted to the full message set, with bootstrap 95\% confidence intervals.}
\label{fig:study2}
\end{figure}

\paragraph{Study 2a} Both AI conditions improved assisted practice (Table~\ref{tab:s2a}, Figure~\ref{fig:study2}A). The estimate was $g = 0.50$, 95\% CI $[0.17, 0.83]$, for unrestricted AI and $g = 1.21$, $[0.92, 1.50]$, for the guardrailed tutor. On the immediate unaided exam the estimate for unrestricted AI was negative, $g = -0.21$, $[-0.48, 0.06]$, with CR2 $p = .112$ and wild bootstrap $p = .111$. The regression coefficient ($-0.054$ on a 0 to 1 scale) matches the original report. The wider interval reflects corrections for small samples with 44 clusters. For the guardrailed tutor the exam estimate was close to zero, $g = -0.02$, $[-0.15, 0.12]$, but equivalence within $\pm 0.10$~SD was not established ($p = .098$).

The experiment had limited precision for the unaided exam. With 13 unrestricted AI, 14 tutor and 17 control classes, the smallest exam effect detectable with 80\% power at a two-sided $\alpha$ of .05 was $g = 0.37$ for unrestricted AI, and power to detect a harm of $g = 0.20$ was 0.32 (Supplementary Section~S2 and Table~S2). The data were compatible with equivalence only within $\pm 0.43$~SD for unrestricted AI and $\pm 0.13$~SD for the tutor. In contrast, the gap between assisted and unaided performance was large, with intervals well away from zero, in both conditions: $g = 0.71$, $[0.38, 1.04]$, for unrestricted AI and $g = 1.23$, $[0.99, 1.46]$, for the tutor. The evidence did not support H3, which predicted a smaller gap for the guardrailed design. The tutor's gap was larger, with a difference of $-0.52$, $[-0.82, -0.21]$ (wild bootstrap $p = .013$), because it raised practice scores more. The two AI conditions did not differ reliably on the exam (raw difference $-0.050$, $[-0.120, 0.020]$). Neither condition met the profile similar to calculators specified in advance, an assisted gain together with an exam effect whose lower bound lies above $-0.10$~SD. For the tutor this reflects imprecision. For unrestricted AI, the data neither establish harm nor rule out a harm of up to 0.43~SD. Standardizing by the SD of student means enlarged the gaps by about a third and the unrestricted exam estimate to $-0.27$ without changing these conclusions. The session scale was made primary after the estimates on the student scale had been seen, and both exam intervals include zero.

In exploratory analyses (Supplementary Section~S2), the exam estimate for unrestricted AI showed no trend across the four sessions (slope $0.04$~SD per session, $[-0.09, 0.17]$), whereas the tutor's practice advantage grew across sessions while its exam effect stayed near zero. Practice gains were larger for students with lower prior grades in both conditions. The prespecified confirmatory test that the unaided cost of unrestricted AI is larger for students with lower prior grades was not supported (interaction $-0.23$, 95\% CI $[-0.52, 0.05]$, $p = .11$, in the opposite direction), and exam effects did not differ reliably by tercile of prior grades.

\begin{table}[htbp]
\centering
\small
\caption{Study 2a: condition effects on assisted practice and the immediate unaided exam.}
\label{tab:s2a}
\resizebox{\linewidth}{!}{%
\begin{tabular}{llrrrr}
\toprule
Outcome & Condition & Coefficient & $g$ & 95\% CI for $g$ & Wild bootstrap $p$ \\
\midrule
Practice (Part 2) & Unrestricted AI & 0.137 & 0.499 & [0.168, 0.829] & .003 \\
Practice (Part 2) & Guardrailed tutor & 0.361 & 1.211 & [0.923, 1.499] & $<$.001 \\
Exam (Part 3) & Unrestricted AI & $-0.054$ & $-0.210$ & [$-0.478$, 0.058] & .111 \\
Exam (Part 3) & Guardrailed tutor & $-0.004$ & $-0.015$ & [$-0.149$, 0.118] & .789 \\
\bottomrule
\end{tabular}
}

\vspace{2pt}
\begin{minipage}{0.95\linewidth}\footnotesize
\textit{Note.} Ordinary least squares with prior grade point average and teacher, session, grader and year fixed effects. CR2 intervals were clustered by class with Satterthwaite degrees of freedom. $g$ uses the pooled within-condition SD of single session scores with Hedges' correction, and its intervals treat that SD as fixed. Scores range from 0 to 1. Restricted wild cluster bootstrap with Webb weights (9{,}999 draws).
\end{minipage}
\end{table}

\paragraph{Study 2b} All estimates in this paragraph are exploratory. As a convergent check, the first message of a conversation was coded as executive in 64\% of conversations with unrestricted AI and 35\% with the tutor, against superficial shares of 56\% and 42\% published by the original authors. The ordering matched and both shares were within 9 percentage points. Across all messages, the executive share was 52\% with unrestricted AI and 31\% with the tutor. Consistent with H4, students with unrestricted access sent a larger share of executive messages per session, by 0.18, $[0.12, 0.25]$ (Satterthwaite $\mathit{df} = 5.6$, Holm-adjusted $p = .004$). The evidence did not support H5. An increase of one SD in executive share was not reliably associated with the exam score in either condition (tutor 0.004 on the 0 to 1 scale, $[-0.014, 0.021]$, $p = .66$; unrestricted AI $-0.002$, $[-0.022, 0.018]$). In a post hoc model without the interaction the pooled association was 0.000, $[-0.012, 0.013]$, or $[-0.05, 0.05]$ in exam SD units. Coding error unrelated to exam scores would weaken this association. The estimated correlation between the model-coded and true shares was about 0.86 to 0.89, which widens the interval only to about $[-0.05, 0.06]$~SD. In a worst case with a correlation of 0.5, the interval would be about $[-0.09, 0.10]$~SD, which makes moderate or large associations unlikely. Because misclassification was worse in the tutor condition, this rough correction is an approximation. The same share was associated with a higher practice score in the tutor condition (0.051, $[0.021, 0.081]$, unadjusted $p = .003$) but not with unrestricted AI (0.004, $[-0.024, 0.031]$), with a pooled association of 0.025, $[0.002, 0.047]$. The difference between conditions was not tested. In the sample coded by hand, weighted to the full message set, answer requests made up 15\% of messages with the tutor and 46\% with unrestricted AI, a difference of $-0.31$, $[-0.41, -0.21]$, against 30\% and 49\% under the model codes (Figure~\ref{fig:study2}B). These shares exclude pasted problems, and their bootstrap intervals resample messages without accounting for clustering within students, so they are somewhat too narrow. The models often classified a student's own attempt as an answer request (precision 0.57, recall 0.85), more so in the tutor condition.

Within students across sessions, the exam association was also near zero ($-0.005$, $[-0.021, 0.011]$), and follow-up requests for explanation did not modify it (interaction $-0.004$, $[-0.048, 0.040]$), so the worked-example account remains untested. The evidence did not support H6. The association between executive share and overconfidence was imprecise ($-0.05$~SD, $[-0.13, 0.03]$, Holm-adjusted $p = .82$). Weighting sessions by message count did not change the exam estimate. In post hoc checks, unrestricted access raised both the share of answer requests (by 0.12, $[0.07, 0.16]$) and the share of pasted problems (by 0.07, $[0.01, 0.12]$), and neither share was associated with the exam score. A calibration index based on residuals gave the same result for H6 ($-0.05$, $[-0.13, 0.02]$), and a model of student means across sessions also found no association with the exam score (0.011, $[-0.012, 0.035]$). Of the 519 students in the two AI conditions, 518 sent at least one message.

\begin{figure}[t]
\centering
\includegraphics[width=\linewidth]{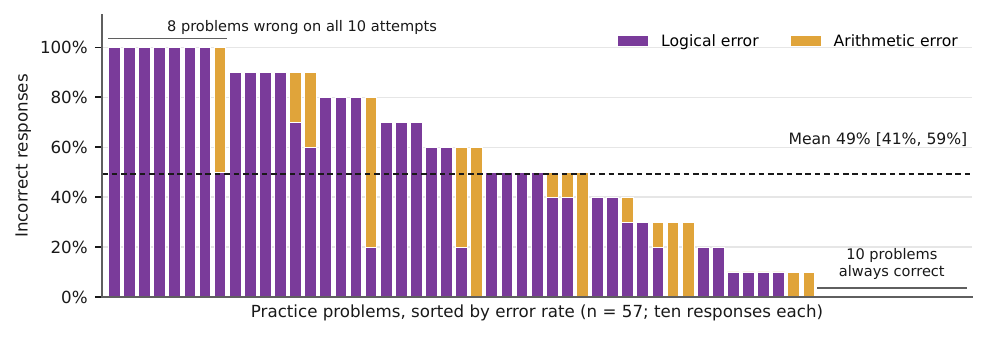}
\caption{Study 2c. Share of the original model's ten responses to each practice problem that were incorrect, split into logical and arithmetic errors. The dashed line shows the mean error rate with its 95\% confidence interval from a bootstrap over problems.}
\label{fig:errors}
\end{figure}

\paragraph{Study 2c} The original model answered incorrectly on 49.1\% of attempts (Figure~\ref{fig:errors}), 95\% CI $[40.5\%, 58.6\%]$. Logical errors accounted for 41.6 percentage points and arithmetic errors for 7.5. On 68.4\% of the problems the ten responses mixed correct and incorrect answers, and 14.0\% of problems were answered incorrectly on all ten attempts. A calculator executes the expression the learner supplies. Most model errors arose in setting up the solution, a step the calculator leaves to the learner. Detecting such errors may require the skill being practiced, but this study did not measure error detection. Analyses of matched problems linking these error rates to exam performance were inconclusive (Supplementary Section~S2).

%======================================================================
\section{General discussion}
\label{sec:discussion}

The calculator evidence supports a conditional conclusion. A tool preserves independent competence when it leaves the target skill to the learner, and it can undermine competence when it performs the target skill during initial learning. The breadth of generative AI may change how often this condition arises because the same system can formulate, reason through and execute solutions in nearly any academic task.

Study~1 provides qualified support for the calculator analogy. In the nine studies that assessed the same learners both ways, AI raised performance by about 0.8 SD while it was available and by about 0.1 SD, not reliably different from zero, once it was removed. The separately modeled gap ($-0.75$) differs slightly from the difference of these estimates. On average, the AI estimates resembled the calculator benchmark for computational skills (0.64 and 0.12): effects were large on assessments that permitted the tool and small and imprecise on assessments without it, and we rate the certainty of the latter as very low. Any useful tool produces some gap between assisted and unaided scores, so the existence of the gap is not the finding. Its size is informative. The paired AI gap of about 0.75~SD was at least as large as each calculator gap, and it arose with unaided effects close to zero. Study~2a is one of the 39 studies; without it, the tool-removed estimate was 0.09 and the paired gap $-0.70$. The average calculator estimate also concealed harm in some subgroups. Calculators used during initial computational learning in Grade~4 slightly lowered tool-free operational skills ($g = -0.15$, 95\% CI $[-0.30, -0.004]$), and in Study~2 unrestricted AI on a task with high overlap produced a negative point estimate ($g = -0.21$). Study~1 could not test whether overlap explains such variation, and the wide prediction interval for the gap allows effects at the study level in either direction. The expanded analysis yielded a small positive unaided estimate, but its added studies were screened after the primary results were known, most candidates remain unassessed, and the estimate fell to about 0.15 when studies at high risk of bias or quasi-experiments were excluded.

The field reanalysis shows that the assisted benefit of AI is large and survives corrections for small samples in this one school, while its consequence for immediate unaided performance is less certain than the original significance test suggested. With 44 classes, corrections for small samples widen the interval for unrestricted AI to include zero, although the point estimate is unchanged. A single experiment of this size cannot distinguish a modest harm from no effect: the smallest exam effect it could detect reliably was about 0.37 SD, almost twice the observed estimate. Under the simplifying assumption of no heterogeneity across studies, about 12 experiments of this size (with normal critical values) would be needed to detect a harm of 0.10 SD. The tutor prompt contained the solutions. Its near zero exam effect cannot be attributed to guardrails alone. A tool with a profile similar to calculators also produces a large gap when it raises assisted scores. The unaided effect is needed to distinguish learning support from substitution, and that effect remains imprecise.

In Study~2b, students with the tutor asked for answers less often, consistent with the intended guardrail. In the tutor condition, however, the frequency of answer-seeking was associated with assisted scores. Associations with unaided scores were close to zero in both conditions, and the association with calibration was inconclusive. This pattern fits the earlier finding that changing help-seeking does not by itself change learning \parencite{aleven2016}. It also qualifies the expectation, drawn from work on fluency and metacognition \parencite{koriat1997,bjork2013,fernandes2026} and from observations of novice programmers \parencite{prather2024}, that obtaining fluent answers inflates confidence, at least at the level of session averages. The language models used for coding fell just short of the prespecified agreement threshold, and their agreement with a human coder was moderate. Because the models overcounted answer requests, mainly in the tutor condition, the difference between conditions is, if anything, understated. Measurement error weakens associations, although the corrected bound reported above makes all but small associations unlikely, although misclassification differed by condition. A session share also averages over problems, whereas the cost of delegation may arise on the specific problems that a student delegates.

\paragraph{Hypotheses} H1 was supported in Study~1 and Study~2a. The first clause of H2 was supported in the paired studies and in the field experiment, but its overlap clause could not be tested. H3 was not supported in Study~2a, where the guardrailed tutor produced the larger gap, and could not be evaluated in Study~1. In the exploratory Study~2b, H4 was supported, and H5 and H6 were not.

\paragraph{Same tool principle, different exposure} For RQ1, the gap between assisted and unaided performance was larger for AI than for calculators by 0.23 to 0.35 SD against benchmarks for computational skills and by 0.02 to 0.22 SD against procedural skills with graphing calculators, but no comparison with a benchmark fixed in advance was precise enough to distinguish the two tools. Only the comparison with the Ellington dissertation values, which were replaced after the AI estimates were known, reached conventional significance (difference 0.51). We propose that calculators and generative AI differ in the frequency of exposure to target-skill overlap. A calculator overlaps with the target skill only in a narrow band of the curriculum, such as early arithmetic, whereas a general-purpose language model can overlap with it in almost any task, because it can formulate as well as execute. This account focuses on which operations the learner retains. It predicts that the same AI system can support one learning goal and impair another.

One difficulty for this account is that the computational benchmark itself involves high overlap, because the calculator performs the computation the test measures, yet it shows no average harm outside Grade~4. Overlap may need to be evaluated relative to the instructional goal. Where calculator studies aimed at problem solving, computation was peripheral even when the test measured it. Most AI studies did not report instructional goals at this level of detail, which limited discrimination among levels of overlap. If the account holds, improving accuracy alone would leave the problem unresolved. An accurate tool that performs the target skill still removes the practice through which that skill develops.

\paragraph{Implications for design and assessment} Design decisions should specify the operations AI performs for a given learning goal. Guardrails that withhold answers changed help-seeking in Study~2b, but the unaided exam did not show a corresponding benefit. Guardrail evaluation should therefore include tool-removed outcomes. Assessment should keep a tool-removed component wherever the target skill overlaps with what the tool can do, as calculator policy did with non-calculator sections.

\paragraph{Limitations} Study~2 concerns one school, one subject, four sessions and an immediate exam. It does not measure delayed retention or transfer. Associations between help-seeking and performance are observational within condition and may reflect reverse causation because students who cannot solve a problem may be more likely to ask for its answer. The within-student analysis addresses stable differences in ability but cannot address difficulty specific to each session. Help-seeking codes were assigned by language models, and a single human coder, the author, checked a sample only after outcome linkage, with moderate agreement. The coder relied on machine translation by a local model for Turkish messages, and short replies were hard to classify even with the preceding turn. A single ``no'', for example, could mean that the student could not answer, wanted the answer, or wanted help. Sessions without messages could not be coded, although only one student in the AI conditions sent no messages at all. The tutor condition confounds guardrails with access to solutions. The model in the field experiment was a 2023 system. The error profile in Study~2c therefore describes the information environment of that study and cannot be generalized to current models. In Study~1, many reports did not establish tool access at assessment, overlap varied little, and few studies measured both conditions. Study~1 coding relied on AI-based coders, and the human check covered 40 of 88 outcomes and was made by the author alone, after the reconciled rules had been written. Initial agreement on test condition was low ($\kappa = 0.42$), which shows that this variable was hard to code from published reports, and the tool-removed estimate depends on it. The expanded estimates rest on studies screened after the primary results were known, on the full texts the author could obtain, and on 164 of 879 candidates from the later searches, which limits their interpretation. The calculator benchmarks come from older literatures with different estimators, curricula and populations and are compared descriptively. 

\paragraph{Future research} Experiments that randomize the operations an AI performs, with delayed and transfer assessments, would test the overlap account directly. Measures of help-seeking and calibration collected during learning would show whether answer-seeking is a cause or a symptom of weak independent competence.

\section{Conclusion}
The paired generative AI estimates show larger average benefits with tool access than after removal. The expanded sensitivity analysis found a small positive unaided estimate that weakened when weaker designs were excluded. The calculator comparisons remain descriptive. Because AI can perform a far wider range of operations than a calculator, the conditions under which calculators reduced unaided performance may arise more often with AI. The available studies could not test this possibility. Students with unrestricted AI sought answers more often, but the frequency of answer-seeking did not reliably predict unaided performance. Assessments should include an unaided component to determine whether assistance supports independent learning.

\section*{Data availability}
Study~2 uses the public replication data of \textcite{bastani2025}, available from the original authors' repository \parencite{bastani2025data}; raw data files are not redistributed. The coded data for Study~1 (all coded outcomes, the expanded sensitivity data and the human check) and the analysis code for both studies are provided as supplementary files. Students' message text is not redistributed.

\section*{Declaration of generative AI and AI-assisted technologies in the manuscript preparation process}
Generative artificial intelligence (GenAI) tools, including large language models (LLMs), were used during manuscript preparation for language refinement, grammar checking, and drafting plots. The author reviewed and verified all outputs, independently checked all analyses and results, and takes full responsibility for the accuracy, integrity, and content of the publication.

\begingroup
\setlength{\emergencystretch}{2em}
\printbibliography

@article{hembree1986,
  title = {Effects of Hand-Held Calculators in Precollege Mathematics Education: A Meta-Analysis},
  journal = {Journal for Research in Mathematics Education},
  year = {1986},
  volume = {17},
  number = {2},
  pages = {83--99},
  doi = {10.2307/749255},
  author = {Hembree, Ray and Dessart, Donald J.},
}

@article{ellington2003,
  title = {A Meta-Analysis of the Effects of Calculators on Students' Achievement and Attitude Levels in Precollege Mathematics Classes},
  journal = {Journal for Research in Mathematics Education},
  year = {2003},
  volume = {34},
  number = {5},
  pages = {433--463},
  doi = {10.2307/30034795},
  author = {Ellington, Aimee J.},
}

@article{ellington2006,
  title = {The Effects of Non-{CAS} Graphing Calculators on Student Achievement and Attitude Levels in Mathematics: A Meta-Analysis},
  journal = {School Science and Mathematics},
  year = {2006},
  volume = {106},
  number = {1},
  pages = {16-26},
  doi = {10.1111/j.1949-8594.2006.tb18067.x},
  author = {Ellington, Aimee J.},
}

@article{bastani2025,
  title = {Generative {AI} Without Guardrails Can Harm Learning: Evidence From High School Mathematics},
  journal = {Proceedings of the National Academy of Sciences},
  year = {2025},
  volume = {122},
  number = {26},
  doi = {10.1073/pnas.2422633122},
  author = {Bastani, Hamsa and Bastani, Osbert and Sungu, Alp and Ge, Haosen and Kabakcı, Özge and Mariman, Rei},
  eid = {e2422633122},
}

@article{barcaui2025,
  title = {{ChatGPT} as a Cognitive Crutch: Evidence From a Randomized Controlled Trial on Knowledge Retention},
  journal = {Social Sciences \& Humanities Open},
  year = {2025},
  doi = {10.1016/j.ssaho.2025.102287},
  author = {Barcaui, André},
  volume = {12},
  eid = {102287},
}

@article{fan2024,
  title = {Beware of Metacognitive Laziness: Effects of Generative Artificial Intelligence on Learning Motivation, Processes, and Performance},
  journal = {British Journal of Educational Technology},
  year = {2025},
  doi = {10.1111/bjet.13544},
  author = {Fan, Yizhou and Tang, Luzhen and Le, Huixiao and Shen, Kejie and Tan, Shufang and Zhao, Yueying and Shen, Yuan and Li, Xinyu and Gašević, Dragan},
  volume = {56},
  number = {2},
  pages = {489-530},
}

@article{kestin2025,
  title = {{AI} Tutoring Outperforms In-Class Active Learning: An {RCT} Introducing a Novel Research-Based Design in an Authentic Educational Setting},
  journal = {Scientific Reports},
  year = {2025},
  doi = {10.1038/s41598-025-97652-6},
  author = {Kestin, Greg and Miller, Kelly and Klales, Anna and Milbourne, Timothy and Ponti, Gregorio},
  volume = {15},
  number = {1},
  eid = {17458},
}

@article{pardos2024,
  title = {{ChatGPT}-Generated Help Produces Learning Gains Equivalent to Human Tutor-Authored Help on Mathematics Skills},
  journal = {PLOS ONE},
  year = {2024},
  doi = {10.1371/journal.pone.0304013},
  author = {Pardos, Zachary A. and Bhandari, Shreya},
  volume = {19},
  number = {5},
  pages = {e0304013},
}

@article{doo2026,
  title = {Meta-Analysis of {ChatGPT}'s Influence on Learning Achievement},
  journal = {The International Review of Research in Open and Distributed Learning},
  year = {2026},
  volume = {27},
  number = {1},
  pages = {265-289},
  doi = {10.19173/irrodl.v27i1.8775},
  author = {Doo, Min Young and Park, Yeonjeong},
}

@article{wei2026,
  title = {Assessing Learning Beyond {AI} Assistance: Assisted Performance and Unaided Retention in Generative {AI}-Supported Learning},
  journal = {Frontiers in Psychology},
  year = {2026},
  doi = {10.3389/fpsyg.2026.2029407},
  author = {Wei, Junjie},
  volume = {17},
  eid = {2029407},
}

@online{lehmann2024,
  title = {{AI} Meets the Classroom: When Do Large Language Models Harm Learning?},
  year = {2024},
  eprint = {2409.09047},
  archivePrefix = {arXiv},
  doi = {10.48550/arXiv.2409.09047},
  author = {Lehmann, Matthias and Cornelius, Philipp B. and Sting, Fabian J.},
  pubstate = {preprint},
  eprinttype = {arxiv},
  note = {Preprint. arXiv version 2, revised 8 March 2025},
}

@inproceedings{liu2026,
  title = {{AI} Assistance Reduces Persistence and Hurts Independent Performance},
  author = {Liu, Grace and Christian, Brian and Dumbalska, Tsvetomira and Bakker, Michiel A and Dubey, Rachit},
  booktitle = {Third Annual Conference on Language Modeling (COLM 2026)},
  year = {2026},
  doi = {10.52202/087202-0651},
  pages = {19628-19657},
}

@article{page2021,
  title = {The {PRISMA} 2020 Statement: An Updated Guideline for Reporting Systematic Reviews},
  journal = {BMJ},
  year = {2021},
  volume = {372},
  pages = {n71},
  doi = {10.1136/bmj.n71},
  author = {Page, Matthew J and McKenzie, Joanne E and Bossuyt, Patrick M and Boutron, Isabelle and Hoffmann, Tammy C and Mulrow, Cynthia D and Shamseer, Larissa and Tetzlaff, Jennifer M and Akl, Elie A and Brennan, Sue E and Chou, Roger and Glanville, Julie and Grimshaw, Jeremy M and Hróbjartsson, Asbjørn and Lalu, Manoj M and Li, Tianjing and Loder, Elizabeth W and Mayo-Wilson, Evan and McDonald, Steve and McGuinness, Luke A and Stewart, Lesley A and Thomas, James and Tricco, Andrea C and Welch, Vivian A and Whiting, Penny and Moher, David},
}

@article{risko2016,
  title = {Cognitive Offloading},
  journal = {Trends in Cognitive Sciences},
  year = {2016},
  volume = {20},
  number = {9},
  pages = {676-688},
  doi = {10.1016/j.tics.2016.07.002},
  author = {Risko, Evan F. and Gilbert, Sam J.},
}

@article{hedges1981,
  title = {Distribution Theory for {Glass}'s Estimator of Effect Size and Related Estimators},
  journal = {Journal of Educational Statistics},
  year = {1981},
  volume = {6},
  number = {2},
  pages = {107-128},
  doi = {10.3102/10769986006002107},
  author = {Hedges, Larry V.},
}

@article{sparrow2011,
  title = {Google Effects on Memory: Cognitive Consequences of Having Information at Our Fingertips},
  journal = {Science},
  year = {2011},
  volume = {333},
  number = {6043},
  pages = {776-778},
  doi = {10.1126/science.1207745},
  author = {Sparrow, Betsy and Liu, Jenny and Wegner, Daniel M.},
}

@article{pustejovsky2018,
  title = {Small-Sample Methods for Cluster-Robust Variance Estimation and Hypothesis Testing in Fixed Effects Models},
  journal = {Journal of Business \& Economic Statistics},
  year = {2018},
  volume = {36},
  number = {4},
  pages = {672-683},
  doi = {10.1080/07350015.2016.1247004},
  author = {Pustejovsky, James E. and Tipton, Elizabeth},
}

@article{nelsonlegall1981,
  title = {Help-seeking: An understudied problem-solving skill in children},
  journal = {Developmental Review},
  year = {1981},
  volume = {1},
  number = {3},
  pages = {224-246},
  doi = {10.1016/0273-2297(81)90019-8},
  author = {Nelson-Le Gall, Sharon},
}

@article{aleven2003,
  title = {Help seeking and help design in interactive learning environments},
  journal = {Review of Educational Research},
  year = {2003},
  volume = {73},
  number = {3},
  pages = {277-320},
  doi = {10.3102/00346543073003277},
  author = {Aleven, Vincent and Stahl, Elmar and Schworm, Silke and Fischer, Frank and Wallace, Raven},
}

@article{slamecka1978,
  title = {The generation effect: Delineation of a phenomenon},
  journal = {Journal of Experimental Psychology: Human Learning and Memory},
  year = {1978},
  volume = {4},
  number = {6},
  pages = {592-604},
  doi = {10.1037/0278-7393.4.6.592},
  author = {Slamecka, Norman J. and Graf, Peter},
}

@article{soderstrom2015,
  title = {Learning versus performance: An integrative review},
  journal = {Perspectives on Psychological Science},
  year = {2015},
  volume = {10},
  number = {2},
  pages = {176-199},
  doi = {10.1177/1745691615569000},
  author = {Soderstrom, Nicholas C. and Bjork, Robert A.},
}

@article{sweller1998,
  title = {Cognitive architecture and instructional design},
  journal = {Educational Psychology Review},
  year = {1998},
  volume = {10},
  number = {3},
  pages = {251-296},
  doi = {10.1023/A:1022193728205},
  author = {Sweller, John and van Merrienboer, Jeroen J. G. and Paas, Fred G. W. C.},
}

@article{atkinson2000,
  title = {Learning from examples: Instructional principles from the worked examples research},
  journal = {Review of Educational Research},
  year = {2000},
  volume = {70},
  number = {2},
  pages = {181-214},
  doi = {10.3102/00346543070002181},
  author = {Atkinson, Robert K. and Derry, Sharon J. and Renkl, Alexander and Wortham, Donald},
}

@article{chi1989,
  title = {Self-explanations: How students study and use examples in learning to solve problems},
  journal = {Cognitive Science},
  year = {1989},
  volume = {13},
  number = {2},
  pages = {145-182},
  doi = {10.1207/s15516709cog1302_1},
  author = {Chi, Michelene T.H. and Bassok, Miriam and Lewis, Matthew W. and Reimann, Peter and Glaser, Robert},
}

@article{koriat1997,
  title = {Monitoring one's own knowledge during study: A cue-utilization approach to judgments of learning},
  journal = {Journal of Experimental Psychology: General},
  year = {1997},
  volume = {126},
  number = {4},
  pages = {349-370},
  doi = {10.1037/0096-3445.126.4.349},
  author = {Koriat, Asher},
}

@article{bjork2013,
  title = {Self-regulated learning: Beliefs, techniques, and illusions},
  journal = {Annual Review of Psychology},
  year = {2013},
  volume = {64},
  pages = {417-444},
  doi = {10.1146/annurev-psych-113011-143823},
  author = {Bjork, Robert A. and Dunlosky, John and Kornell, Nate},
  number = {1},
}

@article{parasuraman2010,
  title = {Complacency and bias in human use of automation: An attentional integration},
  journal = {Human Factors},
  year = {2010},
  volume = {52},
  number = {3},
  pages = {381-410},
  doi = {10.1177/0018720810376055},
  author = {Parasuraman, Raja and Manzey, Dietrich H.},
}

@article{lee2004,
  title = {Trust in automation: Designing for appropriate reliance},
  journal = {Human Factors},
  year = {2004},
  volume = {46},
  number = {1},
  pages = {50-80},
  doi = {10.1518/hfes.46.1.50_30392},
  author = {Lee, J. D. and See, K. A.},
}

@article{fernandes2026,
  title = {{AI} makes you smarter but none the wiser: The disconnect between performance and metacognition},
  journal = {Computers in Human Behavior},
  year = {2026},
  doi = {10.1016/j.chb.2025.108779},
  author = {Fernandes, Daniela and Villa, Steeven and Nicholls, Salla and Haavisto, Otso and Buschek, Daniel and Schmidt, Albrecht and Kosch, Thomas and Shen, Chenxinran and Welsch, Robin},
  volume = {175},
  eid = {108779},
}

@article{stadler2024,
  author = {Stadler, Matthias and Bannert, Maria and Sailer, Michael},
  title = {Cognitive ease at a cost: {LLMs} reduce mental effort but compromise depth in student scientific inquiry},
  journal = {Computers in Human Behavior},
  year = {2024},
  volume = {160},
  pages = {108386},
  doi = {10.1016/j.chb.2024.108386}
}

@article{deng2025,
  author = {Deng, Ruiqi and Jiang, Maoli and Yu, Xinlu and Lu, Yuyan and Liu, Shasha},
  title = {Does {ChatGPT} enhance student learning? {A} systematic review and meta-analysis of experimental studies},
  journal = {Computers \& Education},
  year = {2025},
  volume = {227},
  pages = {105224},
  doi = {10.1016/j.compedu.2024.105224}
}

@article{wu2026,
  author = {Wu, Xinning and Zhu, Pei and Zhang, Jinliang and Yin, Mengwei and Wang, Yingxi},
  title = {{ChatGPT}'s impact on student learning outcomes: A meta-analysis of 35 experimental studies},
  journal = {Humanities and Social Sciences Communications},
  year = {2026},
  volume = {13},
  pages = {684},
  doi = {10.1057/s41599-026-07019-z}
}

@article{darvishi2024,
  author = {Darvishi, Ali and Khosravi, Hassan and Sadiq, Shazia and Ga{\v{s}}evi{\'c}, Dragan and Siemens, George},
  title = {Impact of {AI} assistance on student agency},
  journal = {Computers \& Education},
  year = {2024},
  volume = {210},
  pages = {104967},
  doi = {10.1016/j.compedu.2023.104967}
}

@inproceedings{lee2025,
  author = {Lee, Hao-Ping and Sarkar, Advait and Tankelevitch, Lev and Drosos, Ian and Rintel, Sean and Banks, Richard and Wilson, Nicholas},
  title = {The impact of generative {AI} on critical thinking: Self-reported reductions in cognitive effort and confidence effects from a survey of knowledge workers},
  booktitle = {Proceedings of the 2025 CHI Conference on Human Factors in Computing Systems},
  year = {2025},
  pages = {1--22},
  doi = {10.1145/3706598.3713778}
}

@inproceedings{prather2024,
  author = {Prather, James and Reeves, Brent N. and Leinonen, Juho and MacNeil, Stephen and Randrianasolo, Arisoa S. and Becker, Brett A. and Kimmel, Bailey and Wright, Jared and Briggs, Ben},
  title = {The widening gap: The benefits and harms of generative {AI} for novice programmers},
  booktitle = {Proceedings of the 2024 ACM Conference on International Computing Education Research},
  volume = {1},
  year = {2024},
  pages = {469--486},
  doi = {10.1145/3632620.3671116}
}

@article{aleven2016,
  author = {Aleven, Vincent and Roll, Ido and McLaren, Bruce M. and Koedinger, Kenneth R.},
  title = {Help helps, but only so much: Research on help seeking with intelligent tutoring systems},
  journal = {International Journal of Artificial Intelligence in Education},
  year = {2016},
  volume = {26},
  number = {1},
  pages = {205--223},
  doi = {10.1007/s40593-015-0089-1}
}

@article{kumar2024,
  author = {Kumar, Harsh and Musabirov, Ilya and Reza, Mohi and Shi, Jiakai and Wang, Xinyuan and Williams, Joseph Jay and Kuzminykh, Anastasia and Liut, Michael},
  title = {Guiding students in using {LLMs} in supported learning environments: Effects on interaction dynamics, learner performance, confidence, and trust},
  journal = {Proceedings of the ACM on Human-Computer Interaction},
  year = {2024},
  volume = {8},
  number = {CSCW2},
  pages = {1--30},
  doi = {10.1145/3687038}
}

@online{kuznetsov2026,
  author       = {Kuznetsov, Alexander},
  title        = {Independent Learning after Generative {AI} Support in School Mathematics: A Systematic Review and Assessment-Stratified Meta-Analysis},
  year         = {2026},
  organization = {Research Square},
  doi          = {10.21203/rs.3.rs-11766988/v1},
  pubstate     = {preprint},
  note = {Preprint},
}

@online{cetin2026,
  author       = {family=Çetin, given={\.I}smail, given-i={\.I}},
  title        = {Large Effects, Fragile Evidence: An Umbrella Review of Meta-Analyses on Generative {AI} and Learners' Cognitive Outcomes},
  year         = {2026},
  organization = {Research Square},
  doi          = {10.21203/rs.3.rs-11962728/v1},
  pubstate     = {preprint},
  note = {Preprint},
}

@article{voinea2026,
  author  = {Voinea, Cristina and Porsdam Mann, Sebastian and Savulescu, Julian and Earp, Brian D.},
  title   = {The Calculator Analogy: Epistemic Virtues for Using {LLMs}},
  journal = {Technology in Society},
  year    = {2026},
  volume  = {85},
  eid     = {103198},
  doi     = {10.1016/j.techsoc.2025.103198},
}

@article{nakamura2026,
  author  = {Nakamura, Daiki},
  title   = {Augmentation or Erosion? {Regulating} Cognitive Offloading in Generative {AI}-Supported {STEM} Learning},
  journal = {Educational Psychology Review},
  year    = {2026},
  volume  = {38},
  number  = {1},
  eid     = {124},
  doi     = {10.1007/s10648-026-10224-6},
}

@dataset{bastani2025data,
  author = {Bastani, Hamsa and Bastani, Osbert and Sungu, Alp and Ge, Haosen and Kabakc{\i}, {\"O}zge and Mariman, Rei},
  title  = {{GenAICanHarmLearning}: Replication data and code for ``Generative {AI} without guardrails can harm learning''},
  year   = {2025},
  publisher = {GitHub},
  url    = {https://github.com/obastani/GenAICanHarmLearning},
  urldate = {2026-12-22}
}
\endgroup

\end{document}